\documentclass[11pt]{article}

\usepackage{arxiv}
\usepackage{iftex}
\ifPDFTeX
  \usepackage[T1]{fontenc}
  \usepackage[utf8]{inputenc}
  \usepackage{lmodern}
\else
  \usepackage{fontspec}
\fi
\usepackage{amsmath,amssymb,mathtools,bm}
\usepackage{algorithm,algpseudocode}
\usepackage{graphicx,booktabs,caption,subcaption}
\usepackage[section]{placeins}
\usepackage[title]{appendix}
\usepackage[numbers,sort&compress]{natbib}

\usepackage{xcolor}
\usepackage[unicode,colorlinks,allcolors=blue!65!black]{hyperref}

\numberwithin{equation}{section}
\allowdisplaybreaks[3]
\newcommand{\panelgraphic}[1]{%
  \phantomsubcaption
  \makebox[\linewidth]{\raisebox{\dimexpr.85em-\height\relax}{#1}}%
  \llap{\makebox[\linewidth][l]{\sffamily\bfseries\thesubfigure}}%
}
\newcommand{\papertitle}{A discrete perfectly matched layer for the Yee scheme in systems with arbitrary charge}
\title{\papertitle}
\shorttitle{\papertitle}
\newcommand{\authormark}[1]{\texorpdfstring{\textsuperscript{#1}}{}}
\newcommand{\paperauthors}{%
  Haowei Hu\authormark{1}, Jiayi Sun\authormark{1}, Yizhi Zhang\authormark{2},
  Wenxuan Wu\authormark{1},\texorpdfstring{\\}{ }%
  Zhilong Pan\authormark{1}, Xiujie Deng\authormark{3}, Chuanxiang Tang\authormark{1,*}}
\hypersetup{pdftitle={\papertitle},pdfauthor={\paperauthors}}
\author{%
  \parbox{\linewidth}{\centering\normalsize\bfseries\paperauthors}\\[3pt]
  {\small\textsuperscript{1}Department of Engineering Physics, Tsinghua University, Beijing 100084, China}\\
  {\small\textsuperscript{2}Department of Mathematical Sciences, Tsinghua University, Beijing 100084, China}\\
  {\small\textsuperscript{3}Chen-Ning Yang Institute for Advanced Study, Tsinghua University, Beijing 100084, China}\\[1pt]
  {\small\textsuperscript{*}Corresponding author\enspace
   \href{mailto:tang.xuh@mail.tsinghua.edu.cn}{\texttt{tang.xuh@mail.tsinghua.edu.cn}}}%
}
\date{}

\begin{document}
\maketitle


\begin{abstract}
Simulating electromagnetic fields in unbounded vacuum on a finite
computational grid is a fundamental problem in computational
electromagnetics.
The widely used complex-frequency-shifted convolutional perfectly
matched layer (CFS-CPML) suppresses boundary reflections but can
distort the long-range self-fields of charges within the computational
domain. We propose a general approach
to constructing absorbing layers that match the boundary response of
the discrete Maxwell equations on an unbounded grid. For the
three-dimensional Yee scheme, we combine discrete admittance matching
with bilinear time discretization and a curl-free correction to the
initial electric field at the outer wall.
The resulting layer accommodates arbitrary charge and current distributions
in the physical domain and achieves perfect matching at the vacuum
interface for any superposition of vacuum modes.
Compared with CFS-CPML, the method
substantially reduces boundary errors with only modest increases
in computational work and memory use.
\end{abstract}


\section{Introduction}
\label{sec:introduction}


Reproducing the response of an unbounded vacuum on a finite grid is
a central problem in computational electromagnetics~\cite{holtzman2001,kaufmann2008,lagrone2016,kovacs2017}.
In time-domain simulations, waves reflected from the artificial boundary can return
to the region of interest and distort the computed fields.
B\'erenger~\cite{berenger1994} introduced the perfectly matched
layer (PML) to attenuate outgoing waves before they reach the outer
boundary. Chew and Weedon~\cite{chew1994} formulated the PML in
terms of complex coordinate stretching. Roden and Gedney~\cite{roden2000}
implemented the complex-frequency-shifted PML (CFS-PML) of
Kuzuoglu and Mittra~\cite{kuzuoglu1996} using recursive convolution.
Their convolutional formulation (CFS-CPML) is now a widely used
absorbing boundary treatment in finite-difference time-domain
simulations of electromagnetic fields~\cite{giannakis2015,giannopoulos2020}.


For a pulse initially confined to the physical domain, the absorbing
layer can start with zero fields. In particle-in-cell (PIC) simulations~\cite[e.g.][]{na2024},
however, the self-fields of particles well inside the physical domain
can extend into the absorbing layer~\cite{balzarini2015}.
CFS-CPML can distort these fields near the boundary.
Matheron et al.~\cite{matheron2023}
reported a similar problem in simulations of beam-plasma collisions,
where standard absorbing boundary conditions failed to reproduce
the beam self-fields propagating along the transverse boundaries.
For isolated systems with zero net charge, Petropavlovsky and
Tsynkov~\cite{petropavlovsky2017} developed an open boundary
treatment based on a divergence-free extension of the electric field.
No existing open boundary method can handle arbitrary charge
distributions while keeping the per-step runtime comparable to
that of CFS-CPML\@.


We design the absorbing layer to reproduce the boundary response
that the discrete Maxwell equations would give if the grid extended
indefinitely into vacuum. For each mode, this response is characterized
by the discrete admittance, the ratio of the discrete flux to the
field at the boundary. Matching this admittance eliminates interface
reflections while allowing us to modify the propagation factor to
attenuate the field within the layer. Applying this principle to the
three-dimensional Yee scheme~\cite{yee1966}, we develop a discrete PML
and its initialization procedure. We use the bilinear transform to
discretize the stretch in time and, as in CFS-CPML, implement it
with memory variables. During initialization, a curl-free correction
to the electric field at the outer wall preserves electrostatic
equilibrium. The method accommodates arbitrary charge and current
distributions in the physical domain. It matches any superposition
of static fields, time-dependent near fields and outgoing radiation.
Theoretical operation counts show that the layer
requires only modestly more work per time step than CFS-CPML\@.
Across our numerical tests, the proposed method yields
substantially smaller errors than CFS-CPML\@.


\section{Discrete admittance matching on the Yee grid}
\label{sec:matching}

\subsection{Vacuum modes and discrete admittance}
\label{sec:vacuum-modes}


On a cubic grid of spacing \(h\), the Yee scheme~\cite{yee1966} stores
the electric field \(\mathbf E\) at edge midpoints and the magnetic flux
density \(\mathbf B\) at face centers. Each time step advances
\(\mathbf B\) first and then \(\mathbf E\) according to
\begin{equation}\label{eq:yee-leapfrog}
  \begin{aligned}
    c\mathbf B^{n+1/2}
      &= c\mathbf B^{n-1/2} - \nu\,\boldsymbol{\delta}^+\times\mathbf E^n, \\
    \mathbf E^{n+1}
      &= \mathbf E^n + \nu\,\boldsymbol{\delta}^-\times(c\mathbf B^{n+1/2})
         - \frac{\Delta t}{\varepsilon_0}\mathbf J^{n+1/2}.
  \end{aligned}
\end{equation}
Here \(\boldsymbol{\delta}^+\) and \(\boldsymbol{\delta}^-\) denote forward
and backward differences without the factor \(1/h\), and \(\mathbf J\)
is the current density. We choose the time step \(\Delta t\) below
the three-dimensional Courant limit~\cite[Ch.~4]{taflove2005}, so
the Courant number \(\nu=c\Delta t/h\) satisfies \(3\nu^2<1\).
For charge density \(\rho\), the discrete Gauss laws read
\begin{equation}\label{eq:yee-gauss}
  \boldsymbol{\delta}^-\cdot\mathbf E^n = h\rho^n/\varepsilon_0,
  \qquad
  \boldsymbol{\delta}^+\cdot\mathbf B^{n-1/2}=0.
\end{equation}

\begin{figure}[!htbp]
  \centering
  \begin{subfigure}[t]{\linewidth}
    \panelgraphic{\includegraphics[width=0.814\linewidth]{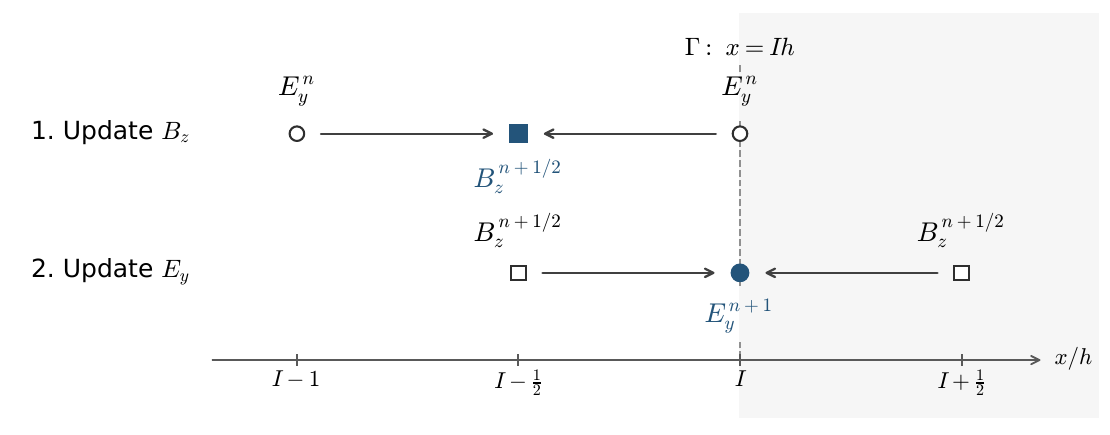}}
    \label{fig:yee-stencil}
  \end{subfigure}\par\medskip
  \begin{subfigure}[t]{\linewidth}
    \panelgraphic{\includegraphics[width=0.88\linewidth]{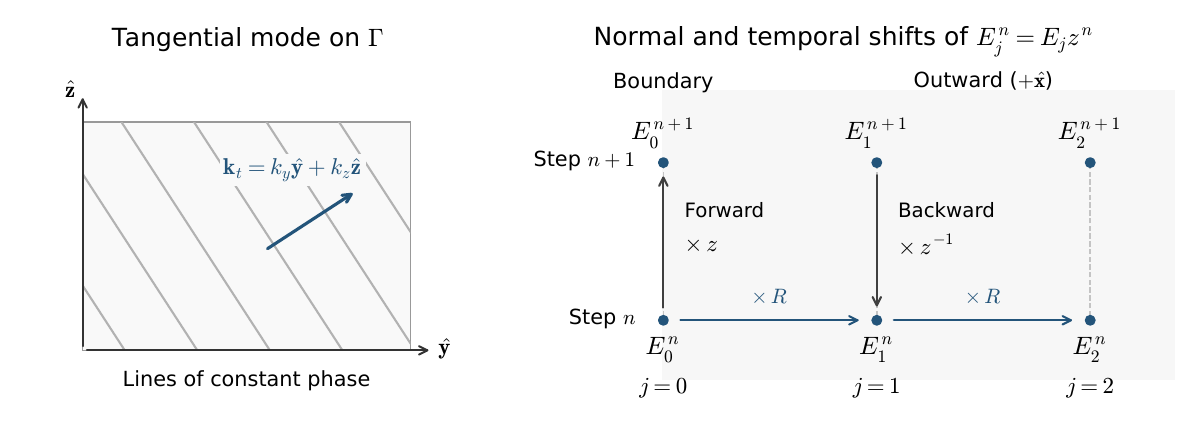}}
    \label{fig:yee-mode}
  \end{subfigure}\par\medskip
  \begin{subfigure}[t]{\linewidth}
    \panelgraphic{\includegraphics[width=0.836\linewidth]{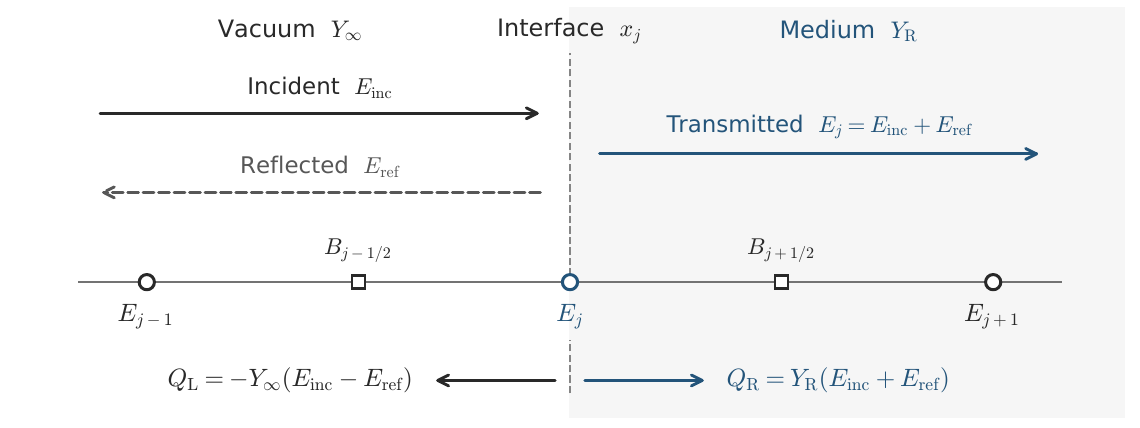}}
    \label{fig:yee-reflection}
  \end{subfigure}
  \caption{\textbf{Vacuum modes and discrete admittance on the Yee grid.}
    \textbf{a,} Updating the boundary electric field requires a magnetic
    field sample half a cell outside the physical domain.
    \textbf{b,} For a tangential Fourier mode, advancing one time step
    multiplies the amplitude by \(z\), and moving one cell outward
    multiplies it by \(R\).
    \textbf{c,} The upper arrows show the incident, reflected and
    transmitted waves. The lower arrows give the reference directions
    for the cell fluxes \(Q_{\rm L}\) and \(Q_{\rm R}\).}
  \label{fig:vacuum-admittance}
\end{figure}

Consider the right boundary \(\Gamma\) at \(x=Ih\)
(Fig.~\ref{fig:yee-stencil}). The normal difference that updates
\(B_z^{n+1/2}(I-\tfrac12)\) uses only \(E_y^n(I-1)\) and \(E_y^n(I)\).
The subsequent update of \(E_y^{n+1}(I)\) also requires
\(B_z^{n+1/2}(I+\tfrac12)\), half a cell outside the physical domain.

In the source-free exterior, we subtract consecutive electric updates
in Eq.~\eqref{eq:yee-leapfrog} and use the magnetic update to eliminate
\(\mathbf B\). Applying Gauss's law~\eqref{eq:yee-gauss} with
\(\rho^n=0\) then gives
\begin{equation}\label{eq:yee-vacuum-wave}
  \mathbf E^{n+1}-2\mathbf E^n+\mathbf E^{n-1}
  =-\nu^2\boldsymbol{\delta}^-\times
    (\boldsymbol{\delta}^+\times\mathbf E^n)
  =\nu^2\sum_{d=x,y,z}\delta_d^-\delta_d^+\mathbf E^n.
\end{equation}

At \(x_j=(I+j)h\), consider a tangential Fourier mode
\(E_y^n(x_j,\mathbf r_t)=E_j z^n e^{\mathrm{i}\mathbf k_t\cdot\mathbf r_t}\),
where \(\mathbf r_t\) and \(\mathbf k_t=(k_y,k_z)\) denote the in-plane
position and wave vector. By the shift property of the \(Z\)-transform,
one time step forward or backward multiplies the mode by \(z\) or
\(z^{-1}\), respectively (Fig.~\ref{fig:yee-mode}).
For harmonic fields, \(z=e^{-\mathrm{i}\omega\Delta t}\).
Expanding the spatial differences in Eq.~\eqref{eq:yee-vacuum-wave}
and canceling the common factor \(z^n e^{\mathrm{i}\mathbf k_t\cdot\mathbf r_t}\)
gives
\[
  \begin{aligned}
    (z+z^{-1}-2)E_j
    &=\nu^2\Bigl[(E_{j+1}-E_j)-(E_j-E_{j-1})
      + E_j\sum_{d=y,z}\bigl(e^{\mathrm{i}k_d h}-2+e^{-\mathrm{i}k_d h}\bigr)\Bigr]\\
    &=\nu^2\bigl(E_{j+1}-2E_j+E_{j-1}-K_t^2 E_j\bigr),
  \end{aligned}
\]
where \(K_t^2=4\sum_{d=y,z}\sin^2(k_d h/2)\).
Collecting terms yields
\begin{equation}\label{eq:yee-normal-recurrence}
  E_{j+1}-(2+P)E_j+E_{j-1}=0,\qquad j\geq 1,\qquad
  P=K_t^2+\frac{z+z^{-1}-2}{\nu^2}.
\end{equation}
By analogy with the time shift in the \(Z\)-transform, we seek a mode
for which moving one cell along the outward normal multiplies the
amplitude by \(R\), so that \(E_{j+1}=R E_j\). Substituting \(E_j=E_0R^j\)
into Eq.~\eqref{eq:yee-normal-recurrence} gives the Yee dispersion
relation~\cite{schneider2001} in terms of \(R\),
\begin{equation}\label{eq:yee-normal-roots}
  R+R^{-1}=2+P.
\end{equation}

At normal incidence, a plane wave traveling in the \(+x\) direction in
vacuum has wave admittance \(B_z/(\mu_0 E_y)=\sqrt{\varepsilon_0/\mu_0}\).
Equal wave admittances on either side of an interface
allow both tangential fields to remain continuous without a reflected wave.

On the Yee grid, \(B_z\) and \(E_y\) are half a cell apart. To compare
the fluxes \(Q_{\rm L}\) and \(Q_{\rm R}\) contributed by the left and
right cells at their common electric field node \(x_j\), we divide
\(P E_j\) equally between them in Eq.~\eqref{eq:yee-normal-recurrence},
\begin{equation}\label{eq:yee-flux-balance}
  \underbrace{(E_j-E_{j-1})+\tfrac{P}{2}E_j}_{Q_{\rm L}}
  +\underbrace{(E_j-E_{j+1})+\tfrac{P}{2}E_j}_{Q_{\rm R}}=0.
\end{equation}
The ratio of the right cell's flux to the field at \(x_j\) plays the
role of a wave admittance. For a mode \(E_{j+1}=R E_j\) in unbounded
vacuum, Eq.~\eqref{eq:yee-normal-roots} gives the dimensionless discrete
admittance~\cite[cf.][Sec.~5.1]{druskin2016}
\begin{equation}\label{eq:yee-admittance}
  Y_\infty\equiv\frac{Q_{\rm R}}{E_j}
  =1-R+\frac{P}{2}=\frac{R^{-1}-R}{2}.
\end{equation}
Each cell thus contributes \(Y_\infty E_a\) at its left endpoint \(a\) and
\(-Y_\infty E_b\) at its right endpoint \(b\).

At the right endpoint \(x_j\) of the vacuum cell
(Fig.~\ref{fig:yee-reflection}), the incident wave contributes
\(-Y_\infty E_{\rm inc}\) to \(Q_{\rm L}\). For the
reflected wave, the multiplier \(R^{-1}\) reverses the sign of the
admittance in Eq.~\eqref{eq:yee-admittance}, giving a contribution of
\(+Y_\infty E_{\rm ref}\).
The medium on the right has admittance \(Y_{\rm R}\) and contributes
\(Q_{\rm R}=Y_{\rm R}E_j\). Continuity of the tangential electric field
and the flux balance in Eq.~\eqref{eq:yee-flux-balance} give
\[
  Y_\infty(E_{\rm inc}-E_{\rm ref})
  =Y_{\rm R}(E_{\rm inc}+E_{\rm ref}).
\]
Solving for the reflection coefficient yields
\begin{equation}\label{eq:interface-reflection}
  A_{\rm r}\equiv\frac{E_{\rm ref}}{E_{\rm inc}}
  =\frac{Y_\infty-Y_{\rm R}}{Y_\infty+Y_{\rm R}}.
\end{equation}
Thus \(Y_{\rm R}=Y_\infty\) eliminates interface reflection even if the
propagation factor changes across the interface~\cite{thirunavukkarasu2011}.

\subsection{Admittance-preserving stretching and the Cayley transform}
\label{sec:cayley}


Following the PML approach~\cite{berenger1994}, we attenuate the field
in the layer while maintaining the matching condition
\(Y_{\rm R}=Y_\infty\) of Eq.~\eqref{eq:interface-reflection}.
This suppresses reflections returning from the outer boundary and
approximates an unbounded vacuum exterior~\cite{asvadurov2003,modave2014}.
At the left endpoint \(a\) of a vacuum cell,
Eq.~\eqref{eq:yee-flux-balance} gives \(Q_a=(1+P/2)E_a-E_b\).
Interchanging \(a\) and \(b\) gives \(Q_b\). This symmetry separates the
cell response into common and differential modes. Define
\(E_\pm=(E_a\pm E_b)/2\) and \(Q_\pm=(Q_a\pm Q_b)/2\).
For a vacuum mode, the endpoint fluxes also satisfy
\((Q_a,Q_b)=Y_\infty(E_a,-E_b)\). Taking half-sums and half-differences
of both expressions for the fluxes gives
\begin{equation}\label{eq:cell-mode-responses}
  \begin{alignedat}{3}
    Q_+ &= \tfrac{P}{2} E_+                 &&= G_+ E_+ &&= Y_\infty E_-, \\
    Q_- &= \left(2+\tfrac{P}{2}\right) E_- &&= G_- E_- &&= Y_\infty E_+.
  \end{alignedat}
\end{equation}
The product and ratio of the response coefficients \(G_\pm\) thus satisfy
\begin{equation}\label{eq:cell-product-ratio}
  G_+G_-=Y_\infty^2=P\left(1+\frac{P}{4}\right),\qquad
  \frac{G_+}{G_-}={\left(\frac{E_-}{E_+}\right)}^2
  \quad (E_+\ne 0).
\end{equation}
The product fixes the squared admittance, while the ratio controls the
relative field difference \(E_-/E_+\) that governs attenuation.

To multiply \(E_-/E_+\) by a nonzero stretch factor \(S_j\) in cell
\(j\), we scale the two coefficients reciprocally,
\begin{equation}\label{eq:cell-stretch}
  G_{+,j}=S_j G_+,\qquad G_{-,j}=\frac{G_-}{S_j}.
\end{equation}
This multiplies the ratio in Eq.~\eqref{eq:cell-product-ratio}
by \(S_j^2\) while preserving \(G_+G_-\).


For a vacuum mode with \(E_b=R E_a\), the ratio of the differential
field to the common field is the Cayley transform of the normal
multiplier \(R\),
\begin{equation}\label{eq:cayley-variable}
  V\equiv\frac{E_-}{E_+}
  =\frac{E_a-E_b}{E_a+E_b}
  =\frac{1-R}{1+R}.
\end{equation}
The reciprocal scaling in Eq.~\eqref{eq:cell-stretch} acts directly on
this variable, \(V\mapsto S_j V\). By Eq.~\eqref{eq:cell-mode-responses},
\(G_{+,j}=Y_\infty S_j V\) and \(G_{-,j} S_j V=Y_\infty\), so the left
and right endpoint admittances remain \(+Y_\infty\) and \(-Y_\infty\),
respectively. Let \(F_j\) denote the propagation
factor across cell \(j\) after stretching, so that \(E_j=F_j E_{j-1}\).
Inverting the Cayley transform gives~\cite[cf.][Sec.~3.2]{druskin2012}
\begin{equation}\label{eq:cayley-multiplier}
  \frac{E_{j-1}-E_j}{E_{j-1}+E_j}
  =\frac{1-F_j}{1+F_j}=S_j V
  \quad\Longrightarrow\quad
  F_j=\frac{1-S_j V}{1+S_j V}.
\end{equation}
For \(S_j=1\), the propagation factor reduces to its vacuum value \(R\).
The mode attenuates across the cell (\(|F_j|<1\)) precisely when
\(\operatorname{Re}(S_j V)>0\).

In a planar layer of \(L\) cells, a mode acquires the same factor \(F_j\)
on both passes through cell \(j\). At the outer wall, a perfect electric
conductor (PEC) reflects the tangential electric field with a sign
reversal, giving an amplitude
reflection coefficient of \(-{\bigl(\prod_{j=1}^{L}F_j\bigr)}^2\) at the
layer entrance. As this reflection coefficient tends to zero, the
boundary response for this mode approaches that of an unbounded vacuum
exterior.

\subsection{Matrix formulation of the interior node equations}
\label{sec:interior-equations}


To obtain a local recurrence for the electric field, we balance the
fluxes from cells \(j\) and \(j+1\) at their shared node \(x_j\).
Equations~\eqref{eq:cell-mode-responses} and~\eqref{eq:cell-stretch} give
\[
  \left(1+\frac{P}{4}\right)
  \left(\frac{E_j-E_{j-1}}{S_j}+\frac{E_j-E_{j+1}}{S_{j+1}}\right)
  +\frac{P}{4}\bigl[S_j(E_{j-1}+E_j)+S_{j+1}(E_j+E_{j+1})\bigr]=0.
\]
Define \({(AE)}_j=(E_{j-1}+E_j)/2\), \({(DE)}_j=E_j-E_{j-1}\)
and \(S=\operatorname{diag}(S_j)\). Collecting terms in \(P\) gives
the matrix form of this three-point recurrence,
\begin{equation}\label{eq:interior-recurrence}
  {\bigl[(K+PM)E\bigr]}_j=0,\qquad
  K=D^{\mathsf T}S^{-1}D,\qquad M=A^{\mathsf T}SA+\tfrac14 K.
\end{equation}


\section{Frequency-domain attenuation and time-domain recurrences}
\label{sec:recurrences}

\subsection{Single-pole stretch and bilinear frequency map}
\label{sec:stretch}


In general, the total field contains Fourier components from all
three ranges of \(P\) in Eq.~\eqref{eq:yee-normal-recurrence}.
For \(-4<P<0\), Eq.~\eqref{eq:yee-normal-roots} gives
\(R=e^{\mathrm{i}q}\) with \(0<q<\pi\). The wave propagates outward
at constant amplitude with a phase advance of \(q\) per cell.
For \(P>0\), \(0<R<1\) gives exponential decay at constant phase.
For \(P<-4\), \(-1<R<0\) gives exponential decay with a sign
reversal from cell to cell.

By Eq.~\eqref{eq:cayley-multiplier}, attenuation requires
\(\operatorname{Re}(S_j V)>0\) in each lossy cell, giving
\begin{equation}\label{eq:stretch-conditions}
  \operatorname{Im}S_j>0 \quad(-4<P<0),\qquad
  \operatorname{Re}S_j>0 \quad(P>0\ \text{or}\ P<-4).
\end{equation}
These conditions also apply when the physical domain encloses
a nonzero net charge.


The continuous-time CFS-PML stretch~\cite{kuzuoglu1996,roden2000,gedney2010} satisfies
Eq.~\eqref{eq:stretch-conditions} for \(\omega>0\),
\begin{equation}\label{eq:cfs-stretch}
  S_j(s)=1+\frac{\sigma_j}{s+\alpha_j},\qquad
  S_j(-\mathrm{i}\omega)
  =1+\frac{\sigma_j(\alpha_j+\mathrm{i}\omega)}{\alpha_j^2+\omega^2}.
\end{equation}
We set \(\sigma_1=0\) and \(\alpha_j,\sigma_j>0\) for \(j\geq2\).
In continuous time with \(\alpha_j=0\) and \(\omega\ne0\),
Eq.~\eqref{eq:cayley-multiplier} recovers Chern's scalar
propagation factor~\cite[Eqs.~(5)--(6)]{chern2019}\,\cite[Thm.~3.4]{hojas2024}.

We discretize the CFS-PML stretch in time with the bilinear
transform~\cite{dong2005}. Zhuansun and Ma~\cite{zhuansun2012}
reported smaller reflection errors with this discretization than
with recursive convolution. We use one real memory variable for each
of \(S_j\) and \(S_j^{-1}\). Among real linear fractional maps,
the four conditions in Appendix~\ref{app:map-uniqueness} uniquely
determine the bilinear transform,
\begin{equation}\label{eq:stretch-map}
  s(z)=\frac{2}{\Delta t}\frac{z-1}{z+1},\qquad
  s(e^{-\mathrm{i}\omega\Delta t})
  =-\mathrm{i}\frac{2}{\Delta t}\tan\frac{\omega\Delta t}{2}.
\end{equation}
For \(0<\omega\Delta t<\pi\), \(s(z)\) is purely imaginary, so
\(\operatorname{Re}[s(z)+\alpha_j]=\alpha_j\).

\subsection{Field updates with three memory variables}
\label{sec:memory}


In the Yee updates~\eqref{eq:yee-leapfrog}, the forward difference
of \(E_y\) drives \(B_z\) at cell midpoints, and the backward
difference of \(B_z\) drives \(E_y\) at nodes. To recover these
two updates from Eq.~\eqref{eq:interior-recurrence}, we factor
the normal difference operator along \(x\).

Let \(\mathcal{Z}\) denote the \(Z\)-transform. In vacuum, Eq.~\eqref{eq:yee-normal-recurrence}
gives \(\delta_x^-D\mathcal{Z}\{E_y^n\}=P\mathcal{Z}\{E_y^n\}\).
In the layer, substituting \(K=D^{\mathsf T}S^{-1}D\) into
\((K+PM)\mathcal{Z}\{E_y^n\}=0\) and using \(\delta_x^-=-D^{\mathsf T}\)
at interior nodes gives
\begin{equation}\label{eq:yee-factorization}
  \begin{aligned}
    \delta_x^-\bigl(S^{-1}D\mathcal{Z}\{E_y^n\}\bigr)
      &=-K\mathcal{Z}\{E_y^n\}=PM\mathcal{Z}\{E_y^n\},\\
    (M^{-1}\delta_x^-)(S^{-1}D)\mathcal{Z}\{E_y^n\}
      &=P\mathcal{Z}\{E_y^n\}.
  \end{aligned}
\end{equation}
We thus replace \(D\) by \(S^{-1}D\) in the magnetic field update
and \(\delta_x^-\) by \(M^{-1}\delta_x^-\) in the electric field
update.

\noindent\textit{Magnetic field update.}
At the midpoint of cell \(j\), the vacuum update for \(B_z\) in
Eq.~\eqref{eq:yee-leapfrog} reads
\begin{equation}\label{eq:faraday-vacuum}
  \begin{aligned}
    cB_{z,j-1/2}^{n+1/2}-cB_{z,j-1/2}^{n-1/2}
      &=-\nu d_{E,j}^n+\nu{(\delta_y^+E_x^n)}_{j-1/2},\\
    d_{E,j}^n&=E_{y,j}^n-E_{y,j-1}^n={(DE_y^n)}_j.
  \end{aligned}
\end{equation}
In the layer, we replace \(d_{E,j}^n\) in Eq.~\eqref{eq:faraday-vacuum}
by the corrected difference \(\widetilde d_{E,j}^n\). The forward
operator in Eq.~\eqref{eq:yee-factorization} uses the local inverse
stretch of Zhuansun and Ma~\cite[Eq.~(9), \(\kappa_i=1\)]{zhuansun2012},
\[
  \begin{aligned}
    \mathcal{Z}\{\widetilde d_{E,j}^n\}
      &=S_j^{-1}{\bigl(D\mathcal{Z}\{E_y^n\}\bigr)}_j
       =S_j^{-1}\mathcal{Z}\{d_{E,j}^n\},\\
    S_j^{-1}&=1-\frac{\sigma_j}{s(z)+\alpha_j+\sigma_j}.
  \end{aligned}
\]
Applying the recurrence in Appendix~\ref{app:branch-recurrence} to
\(S_j^{-1}\) gives, with one memory variable \(h_{E,j}\) per lossy cell,
\begin{equation}\label{eq:faraday-memory}
  \begin{aligned}
    \widetilde d_{E,j}^n
      &=(1+c_{E,j})d_{E,j}^n+h_{E,j}^n,\\
    cB_{z,j-1/2}^{n+1/2}
      &=cB_{z,j-1/2}^{n-1/2}-\nu\widetilde d_{E,j}^n
        +\nu{(\delta_y^+E_x^n)}_{j-1/2},\\
    h_{E,j}^{n+1}
      &=b_{E,j}h_{E,j}^n+g_{E,j}d_{E,j}^n.
  \end{aligned}
\end{equation}


\noindent\textit{Electric field update.}
Similarly, Eq.~\eqref{eq:yee-leapfrog} gives the vacuum update for
\(E_y\) at node \(j\),
\begin{equation}\label{eq:ampere-vacuum}
  \begin{aligned}
    E_{y,j}^{n+1}-E_{y,j}^n
      &=-\nu c\,q_j^n+\nu c\,{(\delta_z^-B_x^{n+1/2})}_j,\\
    q_j^n&=B_{z,j+1/2}^{n+1/2}-B_{z,j-1/2}^{n+1/2}
          ={(\delta_x^-B_z^{n+1/2})}_j.
  \end{aligned}
\end{equation}
In the layer, we replace \(q_j^n\) in Eq.~\eqref{eq:ampere-vacuum}
by the corrected difference \(\widetilde q_j^n\). The backward
operator in Eq.~\eqref{eq:yee-factorization} gives
\[
  \mathcal{Z}\{\widetilde q^n\}
    =M^{-1}\delta_x^-\mathcal{Z}\{B_z^{n+1/2}\}
    =M^{-1}\mathcal{Z}\{q^n\}.
\]
To apply the recurrence in Appendix~\ref{app:branch-recurrence},
we multiply both sides by \(M\) and obtain
\(M\mathcal{Z}\{\widetilde q^n\}=\mathcal{Z}\{q^n\}\).
Expanding \(M\) using Eq.~\eqref{eq:interior-recurrence} gives
\begin{equation}\label{eq:ampere-branches}
  A^{\mathsf T}S\,\mathcal{Z}\{A\widetilde q^n\}
  +D^{\mathsf T}\bigl(\tfrac14 S^{-1}\bigr)\mathcal{Z}\{D\widetilde q^n\}
  =\mathcal{Z}\{q^n\}.
\end{equation}
In Eq.~\eqref{eq:ampere-branches}, the common-mode response \(S_j\) acts on the cell average
\({(A\widetilde q^n)}_j\), and the differential-mode response
\(\tfrac14 S_j^{-1}\) acts on the difference \({(D\widetilde q^n)}_j\).
Both inputs depend on the unknown \(\widetilde q^n\). We first apply
the output relation in Eq.~\eqref{eq:app-branch-update} to the two
branches, with respective memories \(h_{+,j}\) and \(h_{-,j}\),
\[
  A^{\mathsf T}\big[(I+C_+)A\widetilde q^n+h_+^n\big]
  +D^{\mathsf T}\big[(\tfrac14 I+C_-)D\widetilde q^n+h_-^n\big]=q^n,
\]
where \(C_\pm=\operatorname{diag}(c_{\pm,j})\). At step \(n\), the
magnetic difference \(q^n\) and the stored memories \(h_\pm^n\) are
known. Moving the memory terms to the right gives
\begin{equation}\label{eq:ampere-solve}
  \begin{aligned}
    M_0\widetilde q^n&=q^n-A^{\mathsf T}h_+^n-D^{\mathsf T}h_-^n,\\
    M_0&=A^{\mathsf T}(I+C_+)A
         +D^{\mathsf T}\bigl(\tfrac14 I+C_-\bigr)D.
  \end{aligned}
\end{equation}
Each cell couples only its two endpoints, so \(M_0\) is tridiagonal.
With the layer parameters and \(\Delta t\) fixed, we assemble \(M_0\)
once at initialization and reuse it throughout the simulation.
We substitute the solution \(\widetilde q^n\) of Eq.~\eqref{eq:ampere-solve}
for \(q^n\) in Eq.~\eqref{eq:ampere-vacuum} and use its cell averages
and differences in the memory updates of Eq.~\eqref{eq:app-branch-update}.
This gives
\begin{equation}\label{eq:ampere-memories}
  \begin{aligned}
    E_{y,j}^{n+1}
      &=E_{y,j}^n-\nu c\,\widetilde q_j^n
        +\nu c\,{(\delta_z^-B_x^{n+1/2})}_j,\\
    h_{+,j}^{n+1}
      &=b_{+,j}h_{+,j}^n+g_{+,j}{(A\widetilde q^n)}_j,\\
    h_{-,j}^{n+1}
      &=b_{-,j}h_{-,j}^n+g_{-,j}{(D\widetilde q^n)}_j.
  \end{aligned}
\end{equation}

At the outer wall \(j=L\), we impose the PEC conditions
\(E_{y,L}^n=0\) and \(\widetilde q_L^n=0\).
The latter sets the corrected normal difference of the tangential
magnetic field \(B_z\) to zero.
Since \(\sigma_1=0\), the first cell requires no memory and the
two contributions to the off-diagonal entry linking nodes \(0\)
and \(1\) cancel, \(\tfrac14(1+c_{+,1})-(\tfrac14+c_{-,1})=0\).
Thus \(\widetilde q_0^n=q_0^n\), and we solve Eq.~\eqref{eq:ampere-solve}
only at nodes \(1,\ldots,L-1\).

Table~\ref{tab:memory-branches} expresses the three responses derived
from Eq.~\eqref{eq:cfs-stretch} in the form~\eqref{eq:app-single-pole}.
For the bilinear map~\eqref{eq:stretch-map}, Eq.~\eqref{eq:memory-coefficients} gives
\(b_{\ell,j},c_{\ell,j},g_{\ell,j}\) for \(\ell\in\{E,+,-\}\).

\begin{table}[htbp]
  \centering
  \caption{Inputs and parameters for the three memory variables per
    polarization in lossy cell \(j\).}
  \label{tab:memory-branches}
  \begin{tabular}{@{}cccccc@{}}
    \toprule
    Memory & Input at step \(n\) & Response & \(\kappa\) & \(\gamma\) & \(\eta\)\\
    \midrule
    \(h_{E,j}\) & \({(DE_y^n)}_j\) & \(S_j^{-1}\)
      & \(1\) & \(\alpha_j+\sigma_j\) & \(-\sigma_j\)\\
    \(h_{+,j}\) & \({(A\widetilde q^n)}_j\) & \(S_j\)
      & \(1\) & \(\alpha_j\) & \(\sigma_j\)\\
    \(h_{-,j}\) & \({(D\widetilde q^n)}_j\) & \(\tfrac14 S_j^{-1}\)
      & \(1/4\) & \(\alpha_j+\sigma_j\) & \(-\sigma_j/4\)\\
    \bottomrule
  \end{tabular}
\end{table}

Applying Eqs.~\eqref{eq:faraday-memory},~\eqref{eq:ampere-solve}
and~\eqref{eq:ampere-memories} in sequence advances the fields
and all three memory variables by one time step.

\subsection{Separable spatial factors and six-face assembly}
\label{sec:assembly}


Where the \(x\)- and \(y\)-directed layers overlap, the \(B_z\)
update combines the corrected \(x\)-difference of \(E_y\) with the
corrected \(y\)-difference of \(E_x\). To preserve the vacuum update
for a given mode, both terms must acquire the same spatial factor
as \(B_z\). To separate the contributions of the three coordinates,
we introduce a nodal factor \(N_d\) and a half-grid factor \(H_d\)
for each axis \(d\in\{x,y,z\}\). Along \(x\), for example, the
Fourier amplitudes (denoted by hats) satisfy
\begin{equation}\label{eq:staggered-factors}
  \widehat E_{y,j}=N_{x,j}\,\widehat E_{y,0},\qquad
  \widehat B_{z,j-1/2}=H_{x,j-1/2}\,\widehat B_{z,1/2}.
\end{equation}

\begin{figure}[htbp]
  \centering
  \includegraphics[width=0.96\linewidth]{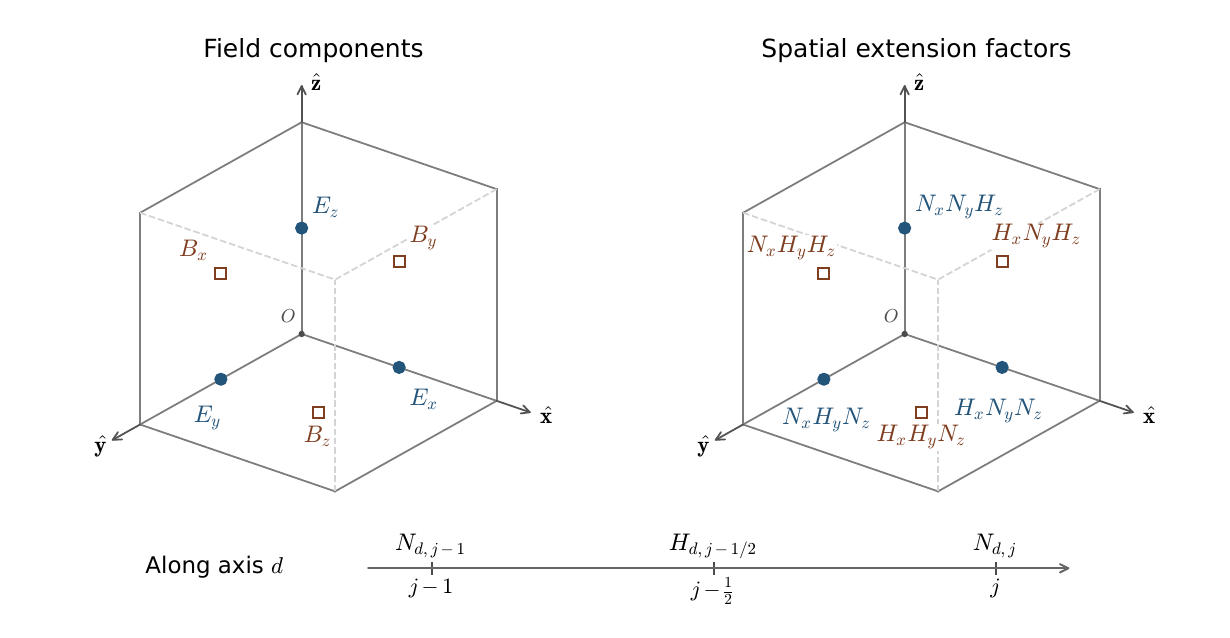}
  \caption{\textbf{Spatial factors in a three-dimensional Yee cell.}
    Each field component on the left corresponds to the product of the
    factors at the same location on the right. Along each axis \(d\),
    integer and half-integer coordinates select \(N_d\) and \(H_d\),
    respectively.}
  \label{fig:factor-positions}
\end{figure}

At each of the six faces, we count cells outward from the interface
and set \(N_{d,0}=H_{d,1/2}=1\). Along each axis \(d\),
Eqs.~\eqref{eq:cayley-variable},~\eqref{eq:cayley-multiplier}
and~\eqref{eq:yee-factorization} give the recurrences and
difference identities
\begin{equation}\label{eq:staggered-differences}
  \begin{aligned}
    N_{d,j}&=F_{d,j}N_{d,j-1},&
    H_{d,j-1/2}&=\frac{1+V_d}{1+S_{d,j}V_d}N_{d,j-1},\\
    S_d^{-1}D_d N_d&=(R_d-1)H_d,&
    M_d^{-1}\delta_d^-H_d&=(1-R_d^{-1})N_d.
  \end{aligned}
\end{equation}
Each stretch \(S_{d,j}\) varies only with depth along \(d\).
Once the vacuum multipliers \(R_x,R_y,R_z\) of the mode are fixed,
we can therefore compute the three pairs \((N_d,H_d)\) independently.
The spatial factor for each field component is the product of the
three factors at its Yee location (Fig.~\ref{fig:factor-positions}).
For example, \(E_x\) carries \(H_x N_y N_z\) and \(B_x\) carries
\(N_x H_y H_z\).

In the \(B_z\) update, the \(x\)-difference acts only on \(N_x\)
in the factor for \(E_y\), and the \(y\)-difference acts only on
\(N_y\) in the factor for \(E_x\). Thus Eq.~\eqref{eq:staggered-differences}
gives
\begin{equation}\label{eq:separable-curl}
  \begin{aligned}
    S_x^{-1}D_x(N_x H_y N_z)&=(R_x-1)H_x H_y N_z,\\
    S_y^{-1}D_y(H_x N_y N_z)&=(R_y-1)H_x H_y N_z.
  \end{aligned}
\end{equation}
Factoring out \(H_x H_y N_z\), the spatial factor of \(B_z\),
in Eq.~\eqref{eq:separable-curl} leaves the vacuum curl.
Likewise, the corrected backward differences
of \(B_z\) along \(x\) and \(B_x\) along \(z\) both carry the
factor \(N_x H_y N_z\) of \(E_y\).
Cyclic permutation of the axes covers the remaining components.
We can thus correct each directional difference
independently and combine the results with the usual curl signs.
Each lossy direction requires one set of memories \((h_E,h_+,h_-)\)
for each of the two polarizations, giving two sets at a face, four
at an edge and six at a corner.

\subsection{Storage and operation counts per face}
\label{sec:cost-per-face}


Along each normal line of a planar face, both schemes store \(6L\)
field values. The two polarizations require \(6(L-1)\) memory
variables in our layer and \(4L\) in CFS-CPML~\cite{roden2000}.
We count each scalar addition, subtraction or multiplication as one
operation. Each Yee step costs \(30L\) operations, and the CFS-CPML
corrections add \(20L\).

At initialization, we factor
\(M_0=L_0\operatorname{diag}(\delta_j)L_0^{\mathsf T}\) and precompute
\(\delta_j^{-1}\). The unit lower bidiagonal factor \(L_0\) has
subdiagonal entries \(\mu_j\).
At each step, we first evaluate the right-hand side of
Eq.~\eqref{eq:ampere-solve} at each interior node \(j\),
\[
  r_j^n=q_j^n-\tfrac12(h_{+,j}^n+h_{+,j+1}^n)
              -(h_{-,j}^n-h_{-,j+1}^n).
\]
Forward and backward substitution then give
\begin{equation}\label{eq:ampere-sweeps}
  \begin{aligned}
    y_1&=r_1^n,&
    y_j&=r_j^n-\mu_{j-1}y_{j-1}
      &&(j=2,\ldots,L-1),\\
    \widetilde q_{L-1}^n&=\delta_{L-1}^{-1}y_{L-1},&
    \widetilde q_j^n&=\delta_j^{-1}y_j-\mu_j\widetilde q_{j+1}^n
      &&(j=L-2,\ldots,1).
  \end{aligned}
\end{equation}
For each polarization, computing \(r_j^n\) costs at most \(5\)
operations per interior node. The sweeps in Eq.~\eqref{eq:ampere-sweeps} add
at most \(2\) and \(3\), respectively. The corrections in
Eqs.~\eqref{eq:faraday-memory} and~\eqref{eq:ampere-memories} add
\(5+8\) operations per lossy cell. Including both polarizations,
the total is at most \(30L+46(L-1)\) operations per line per step.
As \(L\to\infty\), the storage ratio relative to CFS-CPML approaches
\(1.20\), and the upper bound on the operation count ratio approaches
\(1.52\).

\pagebreak[0] 

\section{Initialization of charged self-fields}
\label{sec:initialization}

\subsection{Initial self-fields in the physical domain}
\label{sec:physical-initialization}


Particle positions and velocities at \(t=0\) do not uniquely determine
the initial self-fields. We therefore prescribe a charge-conserving
source history for \(-\infty<t\leq 0\) and compute the retarded
self-fields on the infinite Yee grid by discrete Green's function
convolution~\cite{ma2005,stefanski2015}.
With \(x\) as the normal direction, Kastner's
representation~\cite[Eqs.~(35)--(36)]{kastner2006} gives the kernel
from source plane \(p\) to observation plane \(j\),
\begin{equation}\label{eq:vacuum-green}
  G_{j-p}(\mathbf k_t,z)
  =\frac{h^2 R^{|j-p|}}{R^{-1}-R}
  =\frac{h^2 R^{|j-p|}}{2Y_\infty}.
\end{equation}
Here \(\mathbf k_t=(k_y,k_z)\) is the tangential wave vector and
\(z=e^{-\mathrm i\theta}\), where \(\theta=\omega\Delta t\) for angular
frequency \(\omega\). The second equality follows from the relation
between the vacuum propagation factor \(R\) and the discrete admittance
\(Y_\infty\) in Eq.~\eqref{eq:yee-admittance}.

On each source plane, we apply the multidimensional
\(Z\)-transform~\cite[Eqs.~(5)--(6)]{kastner2006} in time and the two
tangential directions. The inverse transform gives the charge density
for \(n\leq 0\) and the current density for \(n\leq -1\),
\begin{equation}\label{eq:source-spectrum}
  \begin{pmatrix}
    \rho_p^n(\mathbf r_t) \\ \mathbf J_p^{n+1/2}(\mathbf r_t)
  \end{pmatrix}
  =\frac{h^2}{{(2\pi)}^3}\int
    \begin{pmatrix}
      \widehat\rho_p(\mathbf k_t,\theta) \\
      \widehat{\mathbf J}_p(\mathbf k_t,\theta)
    \end{pmatrix}
    z^n e^{\mathrm i\mathbf k_t\cdot\mathbf r_t}\,
    \mathrm d k_y\,\mathrm d k_z\,\mathrm d\theta.
\end{equation}
The charge density is sampled at the node with tangential position
\(\mathbf r_t=(m_y h,m_z h)\) and the current components at the midpoints
of the three edges extending from it in the positive coordinate directions.
The current amplitude \(\widehat{\mathbf J}_p\) includes the half-step
and tangential phase shifts. The integration ranges are
\(-\pi/h\leq k_y,k_z<\pi/h\) and \(-\pi\leq\theta<\pi\).

Convolving the source amplitudes with \(G\) gives the scalar and
vector potentials in the Lorenz gauge.
The Yee differences of these potentials give the field amplitudes,
\begin{equation}\label{eq:vacuum-field-amplitudes}
  \begin{aligned}
    \widehat\phi &= \frac{1}{\varepsilon_0}G\ast_x\widehat\rho,
    &\widehat{\mathbf A} &= \mu_0 G\ast_x\widehat{\mathbf J},\\
    \widehat{\mathbf E} &=-\nabla_h^+\widehat\phi
      -\frac{1-z^{-1}}{\Delta t}\widehat{\mathbf A},
    &\widehat{\mathbf B} &=\nabla_h^+\times\widehat{\mathbf A}.
  \end{aligned}
\end{equation}
Here \(\ast_x\) denotes discrete convolution along \(x\). The gradient
and curl use the forward differences \(\boldsymbol{\delta}^+\) of
Eq.~\eqref{eq:yee-leapfrog}. For \(d=y,z\), a forward shift by \(h\)
multiplies the Fourier mode in Eq.~\eqref{eq:source-spectrum} by
\(e^{\mathrm i k_d h}\). Thus
\[
  {(\nabla_h^+\widehat\phi)}_j
  =\frac{1}{h}{(\boldsymbol{\delta}^+\widehat\phi)}_j
  =\frac{1}{h}
    \begin{pmatrix}
      \widehat\phi_{j+1}-\widehat\phi_j \\
      (e^{\mathrm i k_y h}-1)\widehat\phi_j \\
      (e^{\mathrm i k_z h}-1)\widehat\phi_j
    \end{pmatrix}.
\]

With the time indexing of Eq.~\eqref{eq:source-spectrum},
\(\mathbf E^0\) and \(\mathbf B^{-1/2}\) correspond to \(n=0\) and
\(n=-1\), respectively. The inverse transforms in time and the
tangential coordinates~\cite[Eqs.~(21) and~(37)]{kastner2006} then
give the initial self-fields in the physical domain,
\begin{equation}\label{eq:initial-self-fields}
  \begin{pmatrix}
    \mathbf E_j^0(\mathbf r_t) \\ \mathbf B_j^{-1/2}(\mathbf r_t)
  \end{pmatrix}
  =\frac{h^2}{{(2\pi)}^3}\int
    \begin{pmatrix}
      \widehat{\mathbf E}_j \\ z^{-1}\widehat{\mathbf B}_j
    \end{pmatrix}
    e^{\mathrm i\mathbf k_t\cdot\mathbf r_t}\,
    \mathrm d k_y\,\mathrm d k_z\,\mathrm d\theta.
\end{equation}

\subsection{Initial fields and memory variables in the absorbing layer}
\label{sec:layer-initialization}


Consider a source-free layer to the right of the interface \(j=0\).
For a source plane \(p\leq 0\) and an observation plane \(j\geq 0\),
the stretch preserves the response \(G_{-p}\) at the interface and
replaces the vacuum propagation factor \(R^j\) in Eq.~\eqref{eq:vacuum-green}
by the nodal factor \(N_{x,j}\) of Eq.~\eqref{eq:staggered-differences}.
The vacuum and stretched Green's functions are thus
\begin{equation}\label{eq:stretched-green}
  G_{j-p}=G_{-p}R^j,\qquad
  \widetilde G_{j,p}=G_{-p}N_{x,j}.
\end{equation}
In Eq.~\eqref{eq:vacuum-field-amplitudes}, \(\phi\) is collocated
with \(\rho\) at Yee nodes and each \(A_d\) with \(J_d\) at edge
midpoints~\cite[Sec.~II.A]{ryu2016}. Applying Eq.~\eqref{eq:stretched-green} at these locations
gives \(N_{x,j}\) for \(\phi\), \(A_y\) and \(A_z\), and
\(H_{x,j-1/2}\) for \(A_x\).
\begin{equation}\label{eq:stretched-potentials}
  \begin{aligned}
    \widehat{\widetilde\phi}_j
      &=\frac{1}{\varepsilon_0}
        \sum_{p\leq 0}\widetilde G_{j,p}\widehat\rho_p
       =\frac{N_{x,j}}{\varepsilon_0}{(G\ast_x\widehat\rho)}_0
       =N_{x,j}\widehat\phi_0,\\
    \widehat{\widetilde A}_{d,j}
      &=\mu_0 N_{x,j}{(G\ast_x\widehat J_d)}_0
       =N_{x,j}\widehat A_{d,0},\qquad d=y,z,\\
    \widehat{\widetilde A}_{x,j-1/2}
      &=\mu_0 H_{x,j-1/2}{(G\ast_x\widehat J_x)}_0
       =H_{x,j-1/2}\widehat A_{x,1/2}.
  \end{aligned}
\end{equation}
Both terms in \(E_y\) carry \(N_{x,j}\). In \(B_z\), the stretched
\(x\)-difference of \(A_y\) gives \((R-1)H_{x,j-1/2}\widehat A_{y,0}/h\)
by Eq.~\eqref{eq:staggered-differences} and hence carries the same
factor \(H_{x,j-1/2}\) as the \(y\)-difference of \(A_x\).
The self-fields obtained from the stretched Green's function thus
obey the same modal relations as in Eq.~\eqref{eq:staggered-factors},
\begin{equation}\label{eq:stretched-field-amplitudes}
  \begin{aligned}
    \widehat{\widetilde E}_{y,j}
      &=N_{x,j}\widehat E_{y,0}
       =\frac{N_{x,j}}{R^j}\widehat E_{y,j},\\
    \widehat{\widetilde B}_{z,j-1/2}
      &=H_{x,j-1/2}\widehat B_{z,1/2}
       =\frac{H_{x,j-1/2}}{R^{j-1}}\widehat B_{z,j-1/2}.
  \end{aligned}
\end{equation}
The ratios in each direction multiply the vacuum amplitudes at the
same Yee locations. We combine them as in Section~\ref{sec:assembly}
before superposing the modes in Eq.~\eqref{eq:initial-self-fields}.
The initial self-fields
\(\widetilde{\mathbf E}^0\) and \(\widetilde{\mathbf B}^{-1/2}\)
thus already incorporate the spatial attenuation that the layer
imposes on each mode during time stepping.


For each mode of the charge and current histories in
Eq.~\eqref{eq:source-spectrum}, we form the three memory inputs
before summing the field contributions. The input to \(h_E\) is the
uncorrected forward difference of the layer electric field in
Eq.~\eqref{eq:stretched-field-amplitudes}. For \(h_+\) and \(h_-\),
we compute the corrected magnetic difference \(\widetilde q\)
alongside \(\widetilde B_z\) from the same current spectrum.
Using Eq.~\eqref{eq:staggered-differences}, we obtain
\begin{equation}\label{eq:initial-field-differences}
  \begin{aligned}
    \widehat d_{E,j}
      &={\bigl(D\widehat{\widetilde E}_y\bigr)}_j
       =(N_{x,j}-N_{x,j-1})\widehat E_{y,0},\\
    \widehat{\widetilde q}_j
      &={\bigl(M_x^{-1}\delta_x^-\widehat{\widetilde B}_z\bigr)}_j
       =(1-R^{-1})N_{x,j}\widehat B_{z,1/2}.
  \end{aligned}
\end{equation}
The cell average and difference of \(\widehat{\widetilde q}\) in
Eq.~\eqref{eq:initial-field-differences} give the other two inputs
in Table~\ref{tab:initial-memory-inputs}.
Since \(\widetilde q^n\) uses \(\widetilde B_z^{n+1/2}\), both carry
the time factor \(z^n\).

\begin{table}[htbp]
  \centering
  \caption{Modal inputs for the three memory variables associated
    with the \(x\)-differences of \(E_y\) and \(B_z\).}
  \label{tab:initial-memory-inputs}
  \begin{tabular}{@{}ccc@{}}
    \toprule
    Memory & Field amplitude & Input amplitude \(\widehat d\)\\
    \midrule
    \(h_E\) & \(\widehat{\widetilde E}_y\) & \(D\widehat{\widetilde E}_y\)\\
    \(h_+\) & \(\widehat{\widetilde B}_z\) & \(A\widehat{\widetilde q}\)\\
    \(h_-\) & \(\widehat{\widetilde B}_z\) & \(D\widehat{\widetilde q}\)\\
    \bottomrule
  \end{tabular}
\end{table}

Each memory obeys \(h^{n+1}=bh^n+gd^n\) by
Eq.~\eqref{eq:app-branch-update}, with \(b\) and \(g\) given by
Table~\ref{tab:memory-branches} and Eq.~\eqref{eq:memory-coefficients}.
The last input to \(h^0\) is \(d^{-1}\), which uses
\(\widetilde E_y^{-1}\) for \(h_E\) and \(\widetilde B_z^{-1/2}\)
for \(h_+\) and \(h_-\). For bounded inputs and \(|b|<1\), the
causal solution at \(n=0\) is
\begin{equation}\label{eq:initial-memory-history}
  h^0=g\sum_{k=1}^{\infty}b^{k-1}d^{-k}.
\end{equation}
For a single mode \(d^n=\widehat d\,z^n\), the geometric series
in Eq.~\eqref{eq:initial-memory-history} has ratio \(b/z\) and sums to
\begin{equation}\label{eq:initial-memory-mode}
  h_{\mathrm{mode}}^0=\frac{g}{z-b}\,\widehat d.
\end{equation}
We accumulate these contributions in the same quadrature as the
fields in Eq.~\eqref{eq:initial-self-fields}, obtaining the initial
state of the open layer,
\[
  \widetilde{\mathcal X}^0=
  \bigl(\widetilde{\mathbf E}^0,\widetilde{\mathbf B}^{-1/2},
        \widetilde h_E^0,\widetilde h_+^0,\widetilde h_-^0\bigr).
\]

\subsection{Outer boundary correction and initialization algorithm}
\label{sec:outer-correction}


The open-layer field \(\widetilde{\mathbf E}^0\) generally violates
the PEC condition \(\mathbf E_{\parallel}=0\) at the outer wall.
Simply setting the tangential field to zero can change the discrete
curl in adjacent cells and launch spurious waves even when all charges
are at rest. We require the finite layer to preserve electrostatic
equilibrium exactly. This leads to three conditions on the correction.
\begin{enumerate}
  \renewcommand{\theenumi}{\roman{enumi}}
  \renewcommand{\labelenumi}{(\theenumi)}
  \item\label{cond:physical-fields} \textit{Physical domain.}
    The initial fields \(\mathbf E^0\) and \(\mathbf B^{-1/2}\) in
    the physical domain and the normal electric flux at the interface
    must remain unchanged.
  \item\label{cond:wall-pec} \textit{PEC boundary.}
    The corrected electrostatic field \(\mathbf E_\star\) must satisfy
    \({(\mathbf E_\star)}_{\parallel}=\mathbf 0\) on all six outer
    faces \(\Gamma_{\rm wall}\).
  \item\label{cond:static-curl} \textit{Zero curl.}
    To keep \(\mathbf B=\mathbf 0\) in electrostatic equilibrium,
    \(\mathbf E_\star\) and its memory must yield zero discrete curl
    in the magnetic update~\eqref{eq:faraday-memory}.
\end{enumerate}

We confine the correction to the outermost layer of Yee cells.
It affects only the electric field on edges touching the wall and
the \(h_E\) memories whose inputs involve these edges.
For \(L\geq 2\), these edges lie outside the stencils for the
physical fields and the interface fluxes, satisfying
condition~(\ref{cond:physical-fields}).

On the infinite Yee grid, we split the initial field into a curl-free
part \(\mathbf E_G\) and a divergence-free remainder
\(\mathbf E^0-\mathbf E_G\). By Gauss's law~\eqref{eq:yee-gauss},
the initial charge density determines \(\mathbf E_G\) even for
moving charges,
\begin{equation}\label{eq:initial-poisson}
  \mathbf E_G=-\nabla_h^+\phi_G,\qquad
  -\Delta_h\phi_G=\frac{\rho^0}{\varepsilon_0},\qquad
  \phi_G\to 0\quad\text{as }|\mathbf x|\to\infty.
\end{equation}
Here \(\Delta_h=\boldsymbol{\delta}^-\cdot\boldsymbol{\delta}^+/h^2\).
We hold \(\mathbf E_G\) fixed as the electrostatic reference and
extend its potential into the layer~\cite[cf.][]{bardi1998,alfonzetti1999} at \(z=1\) by
Eq.~\eqref{eq:stretched-potentials}, obtaining \(\Phi_G\).

To satisfy condition~(\ref{cond:static-curl}), we write the electric
field correction \(\mathbf u\) as a stretched gradient. With
\(G_d=\delta_d^+/[hS_d(1)]\), the corrected electrostatic field is
\begin{equation}\label{eq:static-field-correction}
  \mathbf u=\boldsymbol G\chi,\qquad
  \mathbf E_\star=-\boldsymbol G\Phi_G+\mathbf u
                 =-\boldsymbol G(\Phi_G-\chi).
\end{equation}
Condition~(\ref{cond:wall-pec}) requires \(\Phi_G-\chi\) to be constant
over \(\Gamma_{\rm wall}\). We set this constant to zero and leave
the potential unchanged at all other nodes,
\begin{equation}\label{eq:wall-potential}
  \chi(\mathbf x)=
  \begin{cases}
    \Phi_G(\mathbf x), & \mathbf x\in\Gamma_{\rm wall},\\
    0, & \text{otherwise}.
  \end{cases}
\end{equation}
On an edge along \(d\) with neither endpoint on the wall,
\(\chi\) vanishes at both ends, so \(u_d=G_d\chi=0\).

For moving charges, the divergence-free part of the vacuum field
can have a nonzero tangential component. In the layer, write
\(\widetilde{\mathbf E}^0=-\boldsymbol G\Phi_G+
\widetilde{\mathbf E}_{\rm rem}^0\).
Let \(P_{\rm PEC}\) set the tangential electric field on the wall
to zero. Since \(\mathbf E_\star\) already satisfies the PEC
condition, \(P_{\rm PEC}\) acts only on the remainder,
\[
  P_{\rm PEC}(\widetilde{\mathbf E}^0+\mathbf u)
  =P_{\rm PEC}(\mathbf E_\star+\widetilde{\mathbf E}_{\rm rem}^0)
  =\mathbf E_\star+P_{\rm PEC}\widetilde{\mathbf E}_{\rm rem}^0.
\]
On the return path to the physical domain, each cell with
\(|F_j|<1\) attenuates the reflected mode (Section~\ref{sec:cayley}).

Before applying \(P_{\rm PEC}\), we include the correction
\(\mathbf u\) of Eq.~\eqref{eq:static-field-correction}
in the memory \(h_{E,dk}\) driven by
\(\delta_d^+E_k\), \(d\ne k\). The added input \(\delta_d^+u_k\)
is constant in time. Setting \(z=1\) in
Eq.~\eqref{eq:initial-memory-mode} and substituting the result into
Eq.~\eqref{eq:faraday-memory} gives
\begin{equation}\label{eq:static-memory-correction}
  \begin{aligned}
    \Delta h_{E,dk}
      &=\frac{g_{E,d}}{1-b_{E,d}}\,\delta_d^+u_k,\\
    (1+c_{E,d})\delta_d^+u_k+\Delta h_{E,dk}
      &=\frac{\delta_d^+u_k}{S_d(1)}=hG_d u_k.
  \end{aligned}
\end{equation}
Since each \(S_d(1)\) depends only on its own coordinate, the
stretched differences commute. The static correction therefore adds
no curl to the magnetic update, \(G_d u_k-G_k u_d=(G_d G_k-G_k G_d)\chi=0\).
The magnetic field and the two memories \(h_+\) and \(h_-\)
remain unchanged.

For charges at rest throughout the prescribed history, the remainder
vanishes and \(P_{\rm PEC}\) leaves \(\mathbf E_\star\) unchanged.
With \(h_E\) at its equilibrium value, \(\mathbf B=\mathbf 0\) and
\(h_+=h_-=0\), the state is a fixed point of the current-free updates.
Algorithm~\ref{alg:initialization} gives the complete initial state
\begin{equation}\label{eq:loaded-state}
  \mathcal X^0=\bigl(
    P_{\rm PEC}(\widetilde{\mathbf E}^0+\mathbf u),\,
    \widetilde{\mathbf B}^{-1/2},\,
    \widetilde h_E^0+\Delta h_E,\,
    \widetilde h_+^0,\,\widetilde h_-^0
  \bigr).
\end{equation}


\begin{algorithm}[htbp]
  \caption{Initialization of the fields and memory variables}
  \label{alg:initialization}
  \begin{algorithmic}[1]
    \State Decompose the prescribed charge and current histories
      as in Eq.~\eqref{eq:source-spectrum}.
    \State Compute the physical fields and interface samples
      using Eqs.~\eqref{eq:vacuum-field-amplitudes} and~\eqref{eq:initial-self-fields}.
    \For{each source mode}
      \State Accumulate the layer fields, including the outer wall
        values, using Eq.~\eqref{eq:stretched-field-amplitudes}.
      \State Accumulate the three memories using
        Table~\ref{tab:initial-memory-inputs} and Eq.~\eqref{eq:initial-memory-mode}.
    \EndFor
    \State Compute \(\phi_G\) from \(\rho^0\) by Eq.~\eqref{eq:initial-poisson}
      and extend it to the wall at \(z=1\).
    \State Form \(\chi\) by Eq.~\eqref{eq:wall-potential} and add
      \(\mathbf u=\boldsymbol G\chi\) and \(\Delta h_E\) from
      Eq.~\eqref{eq:static-memory-correction} to the field and memory.
    \State Apply \(P_{\rm PEC}\) to remove the remaining tangential
      electric field on the wall.
    \State Check both Gauss laws~\eqref{eq:yee-gauss} in the physical
      domain using the normal interface samples.
    \State \Return \(\mathcal X^0\) from Eq.~\eqref{eq:loaded-state}.
  \end{algorithmic}
\end{algorithm}


\section{Numerical experiments}
\label{sec:experiments}


Our reference \(U_{\rm ref}^n\) is the solution on an unbounded Yee
grid with vacuum outside the physical domain. We keep \(h\) and
\(\Delta t\) fixed and measure the error in a shell \(\Omega\)
just inside the six faces, where reflected fields first reenter
the physical domain. For the truncated solution
\(U^n=(\mathbf E^n,c\mathbf B^{n-1/2})\), we define
\begin{equation}\label{eq:near-wall-error}
  \varepsilon_\Omega(n)=
  \frac{\lVert U^n-U_{\rm ref}^n\rVert_{2,\Omega}}
       {\max_{m\in W}\lVert U_{\rm ref}^m\rVert_{2,\Omega}},
  \qquad
  \delta_\Omega=\max_{n\in W}\varepsilon_\Omega(n).
\end{equation}
The normalization in Eq.~\eqref{eq:near-wall-error} uses the peak
over the observation window \(W\) so that we can track the error
after a pulse has left the domain. The numerical
setup is given in Appendix~\ref{app:numerical-parameters}.

\begin{figure}[!htbp]
  \centering
  \begin{subfigure}[t]{0.49\linewidth}
    \panelgraphic{\includegraphics[width=\linewidth]{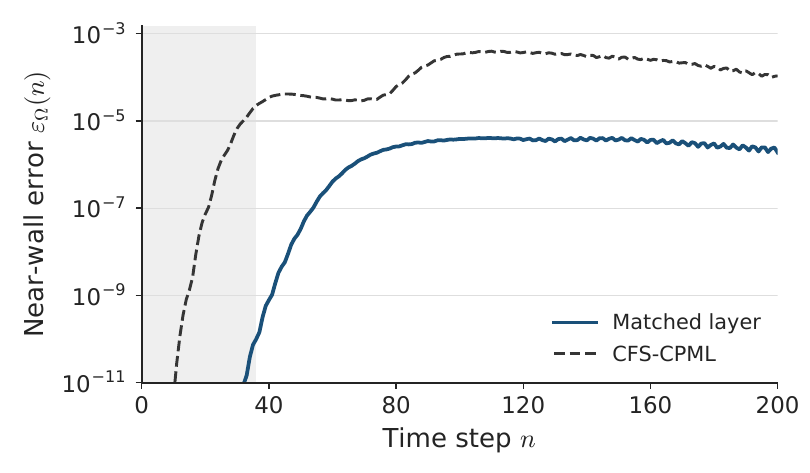}}
    \label{fig:wave-error}
  \end{subfigure}\hfill
  \begin{subfigure}[t]{0.49\linewidth}
    \panelgraphic{\includegraphics[width=\linewidth]{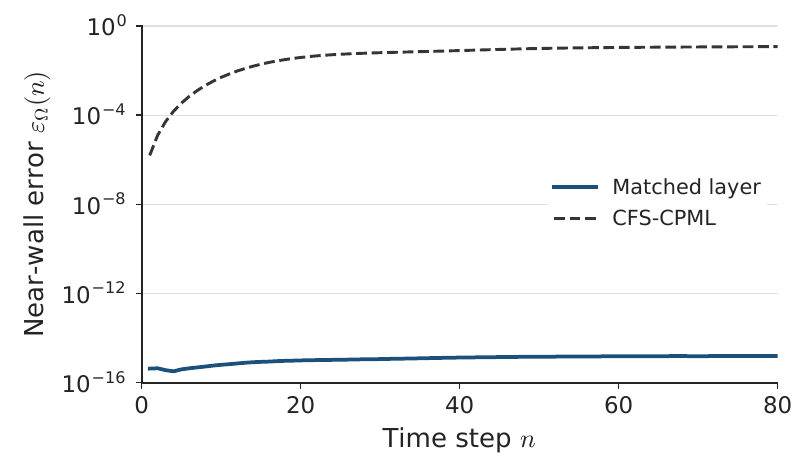}}
    \label{fig:static-hold}
  \end{subfigure}\par\medskip
  \begin{subfigure}[t]{\linewidth}
    \panelgraphic{\includegraphics[width=\linewidth]{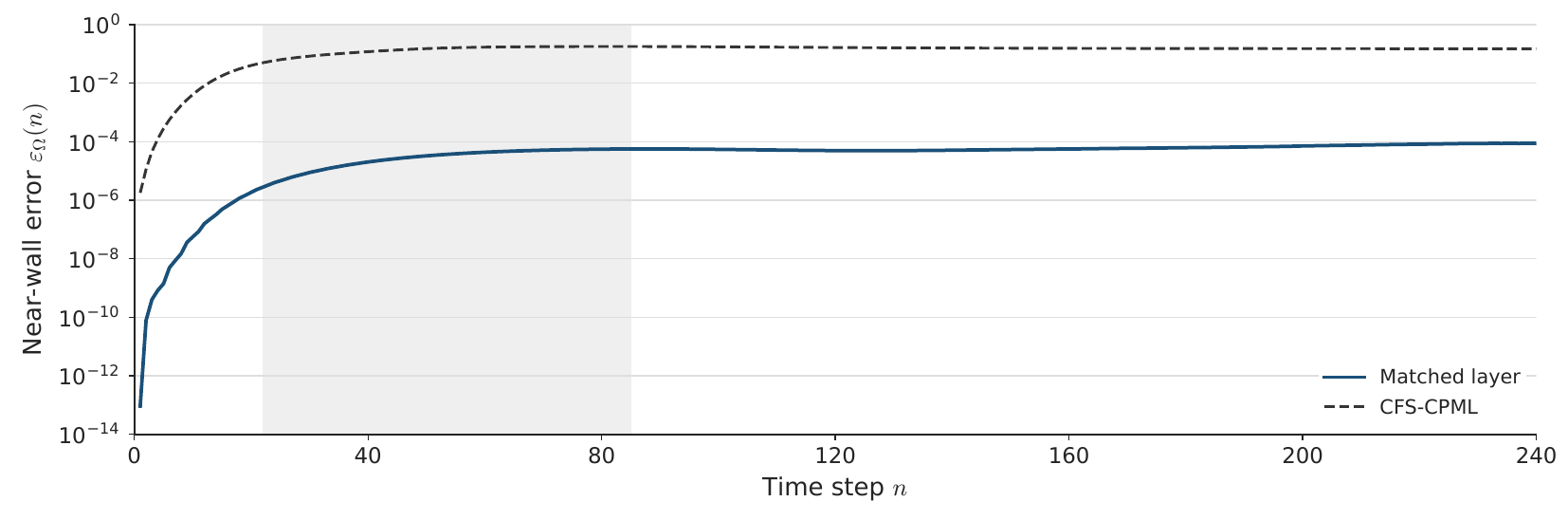}}
    \label{fig:bunch-error}
  \end{subfigure}
  \caption{\textbf{Near-wall errors in three field configurations.}
    \textbf{a,} Spherical pulse. Shading marks the interval during
    which the source is active.
    \textbf{b,} Stationary charge. The error measures drift from
    electrostatic equilibrium.
    \textbf{c,} A nonneutral bunch undergoing magnetic deflection.
    Shading extends from the first particle entry into the magnet
    to the last exit in the reference simulation.}
  \label{fig:near-wall-errors}
\end{figure}

A localized divergence-free current launches a spherical pulse
without generating any charge. The matched layer reduces the peak
near-wall error from \(3.968\times10^{-4}\) with CFS-CPML to
\(4.114\times10^{-6}\), nearly two orders of magnitude
(Fig.~\ref{fig:wave-error}).


For a single stationary charge, the unbounded Yee solution is
constant. The near-wall error therefore measures drift from
electrostatic equilibrium. The peak drift is \(1.189\times10^{-1}\)
for CFS-CPML and \(1.574\times10^{-15}\) for the matched layer
(Fig.~\ref{fig:static-hold}). The latter preserves the equilibrium
of Section~\ref{sec:outer-correction} to roundoff accuracy.


To test the layer with both time-dependent near fields and radiation,
we deflect a nonneutral bunch in a static magnetic field. The
particles and their deposition stencils remain inside the physical
domain throughout the self-consistent PIC simulation.
The peak near-wall error falls from \(1.794\times10^{-1}\) with
CFS-CPML to \(8.841\times10^{-5}\) with the matched layer
(Fig.~\ref{fig:bunch-error}), a reduction of more than three
orders of magnitude.

\begin{figure}[!htbp]
  \centering
  \begin{subfigure}[t]{0.49\linewidth}
    \panelgraphic{\includegraphics[width=\linewidth]{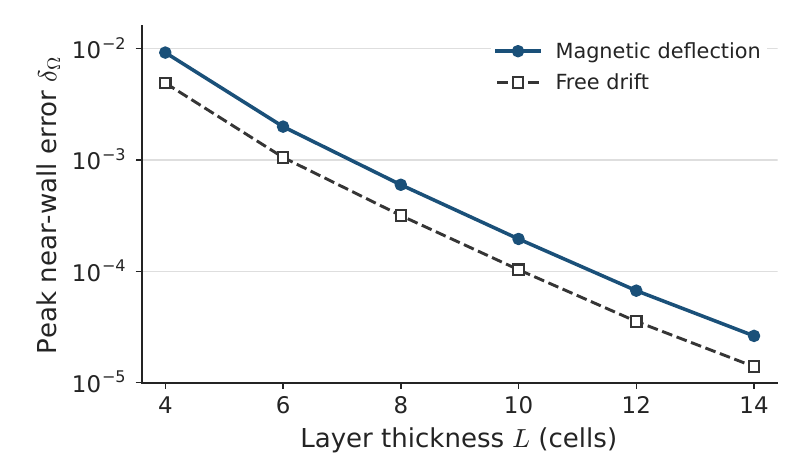}}
    \label{fig:thickness-error}
  \end{subfigure}\hfill
  \begin{subfigure}[t]{0.49\linewidth}
    \panelgraphic{\includegraphics[width=\linewidth]{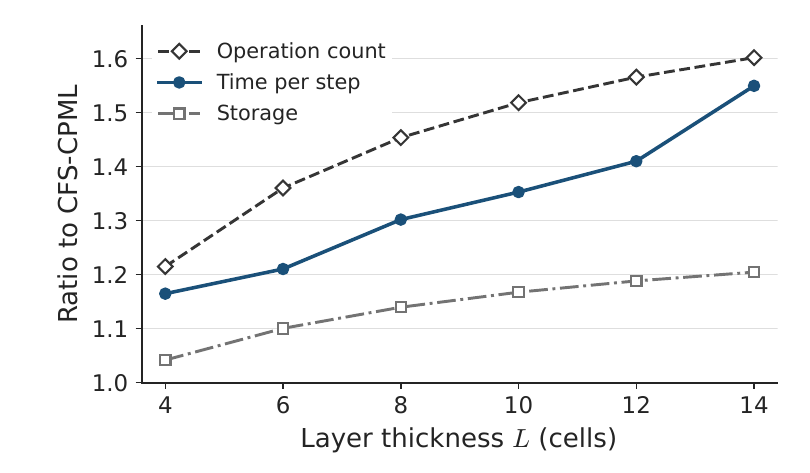}}
    \label{fig:thickness-cost}
  \end{subfigure}
  \caption{\textbf{Accuracy and computational cost versus layer thickness.}
    \textbf{a,} Peak near-wall error of the matched layer for a single
    particle in free drift and under magnetic deflection.
    \textbf{b,} Whole-grid storage, operation count and median time
    per field update relative to CFS-CPML at equal thickness.}
  \label{fig:layer-thickness}
\end{figure}

For a single particle in free drift or undergoing magnetic deflection,
the peak near-wall error decreases monotonically with layer thickness over
the range tested (Fig.~\ref{fig:thickness-error}). In both cases,
\(L=12\) is the smallest tested thickness for which
\(\delta_\Omega<10^{-4}\).

Using the counts in Section~\ref{sec:cost-per-face} for the setup
in Appendix~\ref{app:cost-measurements}, we obtain the storage and
operation count ratios relative to CFS-CPML shown in
Fig.~\ref{fig:thickness-cost}.
The measured storage ratio agrees with the prediction.
The measured time ratio for a full field update over the physical
domain and all six absorbing layers lies slightly below
the operation count ratio. At fixed thickness, the absorbing layers
account for a smaller share of the total work as the domain grows.

\section{Conclusions}
\label{sec:conclusions}

We have developed an open boundary treatment for the Yee scheme
that accommodates arbitrary charge and current distributions in the
physical domain and any superposition of vacuum modes at modest
computational cost. The reflection error decreases monotonically with layer
thickness. For other discretizations of Maxwell's equations, the
same analysis can guide the design of absorbing layers matched to
the discrete vacuum admittance of each scheme. The proposed layer
could eventually replace CFS-CPML as a standard open boundary
treatment in PIC simulations.

\section*{Code and data availability}

The reference implementation, benchmark scripts and data for
Figs.~\ref{fig:near-wall-errors} and~\ref{fig:layer-thickness} are
publicly available at \url{https://github.com/huhw22/Yee-pml}.


\section*{Acknowledgments}

This work was supported by the National Natural Science Foundation
of China (Grant No.~124B2109).

\begin{appendices}

\section{Bilinear discretization of single-pole responses}
\label{app:bilinear-map}

\subsection{Uniqueness of the bilinear frequency map}
\label{app:map-uniqueness}

Let \(s\) denote the Laplace variable. For a lossy cell with
\(\alpha_j,\sigma_j>0\), consider the continuous-time stretch
and its reciprocal,
\begin{equation}\label{eq:app-stretch-pair}
  S_j(s)=1+\frac{\sigma_j}{s+\alpha_j},\qquad
  S_j^{-1}(s)=1-\frac{\sigma_j}{s+\alpha_j+\sigma_j}.
\end{equation}
We seek a discrete realization of each branch with one real memory
variable \(h^n\). For input \(d^n\), output \(y^n\) and \(h^0=0\),
the \(Z\)-transform gives
\begin{equation}\label{eq:app-single-memory}
  \begin{cases}
    y^n=a d^n+h^n,\\
    h^{n+1}=b h^n+g d^n
  \end{cases}
  \quad\Longleftrightarrow\quad
  T(z)=\frac{Y(z)}{D(z)}=a+\frac{g}{z-b}.
\end{equation}

To put both responses in the form of Eq.~\eqref{eq:app-single-memory},
we replace \(s\) in Eq.~\eqref{eq:app-stretch-pair} by a common real
linear fractional map
\begin{equation}\label{eq:app-map-class}
  s(z)=\frac{p_1z+p_0}{q_1z+q_0},\qquad
  p_1q_0-p_0q_1\ne 0,\qquad q_1+q_0\ne 0.
\end{equation}
Indeed, for either branch,
\[
  \frac{1}{s(z)+\gamma}
    =\frac{q_1z+q_0}{(p_1+\gamma q_1)z+p_0+\gamma q_0},
  \qquad \gamma\in\{\alpha_j,\alpha_j+\sigma_j\}.
\]
For \(p_1+\gamma q_1\ne 0\), polynomial division gives
\(T(z)=a+g/(z-b)\) with separate coefficients for each branch.
With \(z=e^{s\Delta t}\) and \(\Delta t>0\), we impose four conditions
to determine \(s(z)\) within the class~\eqref{eq:app-map-class}.

\noindent\textit{(i) Real exponentials.}
For real \(s\), \(e^{st}\) grows or decays without oscillating and
is constant at \(s=0\). We require the discrete differentiation factor
\(s(z)\) to be real and finite for \(z>0\) and to vanish for a constant
input. Since \(q_1+q_0\ne 0\), \(s(1)=0\) gives \(p_0=-p_1\), with
\(p_1\ne 0\) by nonconstancy.

\noindent\textit{(ii) Pure oscillations.}
For \(s=-\mathrm{i}\omega\), the differentiation factor is purely
imaginary. We require \(\operatorname{Re}s(z)=0\) at
\(z=e^{-\mathrm{i}\theta}\) for \(0<\theta=\omega\Delta t<\pi\).
This keeps the real part of \(s(z)+\gamma\) equal to \(\gamma\) in
both branches. Using \(p_0=-p_1\), we obtain
\[
  |q_1z+q_0|^2\operatorname{Re}s(z)
  =p_1\operatorname{Re}\bigl[(z-1)(q_1\bar z+q_0)\bigr]
  =p_1(q_1-q_0)(1-\cos\theta).
\]
Since \(1-\cos\theta>0\), we obtain \(q_1=q_0\ne 0\). Hence
\begin{equation}\label{eq:app-map-family}
  s(z)=\kappa_s\frac{z-1}{z+1},\qquad \kappa_s=p_1/q_1.
\end{equation}

\noindent\textit{(iii) Causality and decay of the local memory.}
Both branches must be causal, and any initial memory must decay
under zero input. For Eq.~\eqref{eq:app-map-family}, causality
requires \(\kappa_s+\gamma\ne 0\). With \(d^n=0\),
Eq.~\eqref{eq:app-single-memory} gives \(h^{n+1}=b h^n\).
Since \(\gamma>0\), the decay condition reduces to
\begin{equation}\label{eq:app-material-pole}
  |b|=\left|\frac{\kappa_s-\gamma}{\kappa_s+\gamma}\right|<1
  \quad\Longleftrightarrow\quad
  4\kappa_s\gamma>0
  \quad\Longleftrightarrow\quad \kappa_s>0.
\end{equation}

\noindent\textit{(iv) Low-frequency normalization.}
The discrete differentiation factor must agree with \(s\) to first
order at \(s=0\). By Eq.~\eqref{eq:app-map-family},
\[
  s(z)=\kappa_s\tanh\!\left(\frac{s\Delta t}{2}\right)
      =\frac{\kappa_s\Delta t}{2}\,s+O(s^3)
      \qquad(s\to 0).
\]
Matching the coefficient of \(s\) gives \(\kappa_s=2/\Delta t\),
which is positive as required by Eq.~\eqref{eq:app-material-pole}. Thus
\begin{equation}\label{eq:app-bilinear-map}
  s(z)=\frac{2}{\Delta t}\frac{z-1}{z+1}.
\end{equation}
This map is real and finite for \(z>0\), vanishes at \(z=1\) and
takes the value \(-\mathrm{i}(2/\Delta t)\tan(\theta/2)\) on the
specified arc. It therefore satisfies all four conditions and is
unique within the class~\eqref{eq:app-map-class}.

\subsection{Time-domain recurrence for a single-pole response}
\label{app:branch-recurrence}

The two responses in Eq.~\eqref{eq:app-stretch-pair} and their
nonzero real multiples share the standard single-pole form
\begin{equation}\label{eq:app-single-pole}
  T_{\rm c}(s)=\kappa+\frac{\eta}{s+\gamma},\qquad
  \kappa,\eta\in\mathbb R,\quad \eta\ne0,\quad \gamma>0.
\end{equation}
Applying the unique bilinear map derived in
Eq.~\eqref{eq:app-bilinear-map} gives
\[
  \begin{aligned}
    T(z)=T_{\rm c}(s(z))
    &=\kappa+\frac{\eta\Delta t(z+1)}
      {(2+\gamma\Delta t)z-(2-\gamma\Delta t)}\\
    &=\kappa+c_{\rm r}\frac{z+1}{z-b}
     =\kappa+c_{\rm r}+\frac{g}{z-b},
  \end{aligned}
\]
where
\begin{equation}\label{eq:memory-coefficients}
  b=\frac{2-\gamma\Delta t}{2+\gamma\Delta t},\qquad
  c_{\rm r}=\frac{\eta\Delta t}{2+\gamma\Delta t},\qquad
  g=(1+b)c_{\rm r}.
\end{equation}
Comparing with Eq.~\eqref{eq:app-single-memory} identifies
\(a=\kappa+c_{\rm r}\) and gives the time-domain recurrence
\begin{equation}\label{eq:app-branch-update}
  y^n=(\kappa+c_{\rm r})d^n+h^n,\qquad
  h^{n+1}=b h^n+g d^n.
\end{equation}


\section{Numerical setup}
\label{app:numerical-parameters}

\subsection{Grids and absorbing layers}

We set \(h=c=\varepsilon_0=1\) and \(\nu=0.5\). The near-wall
shell \(\Omega\) is two cells thick and \(W=\{0,\ldots,N_t\}\).
Table~\ref{tab:test-grids} lists the grid sizes and observation
windows. The layer thickness on each face is \(L=12\), except
in the thickness and cost studies, where \(L=4,6,8,10,12,14\).
The extended reference grids terminate in six cells of CFS-CPML
beyond the additional vacuum cells.

\begin{table}[htbp]
  \centering
  \caption{Physical grid sizes in cells, time steps \(N_t\) and
    additional vacuum cells per face in the reference calculation.
    The stationary reference uses the infinite-lattice Poisson solution~\cite[cf.][]{james1977}.}
  \label{tab:test-grids}
  \begin{tabular}{@{}lcrr@{}}
    \toprule
    Test & Physical grid & \(N_t\) & Extra cells \\
    \midrule
    Spherical pulse    & \(20\times16\times16\) & 200 & 104 \\
    Stationary charge  & \(20\times16\times16\) &  80 & --- \\
    Four-particle bunch & \(76\times16\times16\) & 240 & 90 \\
    Thickness study    & \(20\times16\times16\) &  80 & 44 \\
    \bottomrule
  \end{tabular}
\end{table}

The first cell of the matched layer is unstretched (\(\sigma_1=0\)).
For \(j=2,\ldots,L\), we set
\[
  \sigma_j=2\sqrt{3},\qquad
  S_j(1)=\sqrt{r_{j-1}r_j},\qquad
  \alpha_j=\frac{\sigma_j}{S_j(1)-1},
\]
where \(r_1,\ldots,r_L\) form a geometric progression from
\(\sqrt{3/2}\) to \(\sqrt{40001}\).

For CFS-CPML~\cite{roden2000}, the fractional depth \(\xi\) runs
from zero at the interface to one at the outer wall. We use
\[
  \kappa=1,\qquad
  \sigma=-\frac{(p+1)\log\mathcal R}{2L}\,\xi^p,\qquad
  \alpha=\alpha_{\max}(1-\xi),
\]
with \((p,\mathcal R,\alpha_{\max})=(3,10^{-6},0.05)\), where
\(\mathcal R\) is the target reflection amplitude.

\subsection{Sources, initial states and reference fields}

\paragraph{Spherical pulse.}
All fields and memories start at zero. For \(0\le n<36\) we drive
the center of the box with
\[
  \mathbf J^{n+1/2}=\sin^4(\pi\tau)\sin(6\pi\tau)\,
    \boldsymbol{\delta}^-\times
    \bigl[\mathbf a\,{\max(1-r^2,0)}^4\bigr],
  \qquad \tau=(n+1/2)/36,
\]
where \(r\) is the distance from the center in units of \(3.2h\)
and \(\mathbf a=(0.85,-0.65,1)\). The current vanishes thereafter.
We advance the same source on the extended grid for the reference.

\paragraph{Charged particles.}
We use charge-conserving cloud-in-cell deposition~\cite{hockney1988,villasenor1992}.
We apply the same binomial filter \((1/4,1/2,1/4)\) along each axis
to the deposited charge and current densities and to the fields
interpolated to particles~\cite{birdsall1985,vay2011}.
The relativistic Boris algorithm~\cite{boris1970} advances the particles.
All runs of a given test start with the same physical fields,
particle positions and half-step momenta.
We initialize the matched layer fields and memories from the source
history and apply the PEC correction at the outer wall.
For CFS-CPML we sample the vacuum fields throughout the layer and
set its memories to zero. Each PIC run advances its own particles
and deposits its own current.

\paragraph{Stationary charge.}
We fix \(q=0.02\) at \((5.25,6.35,7.15)h\). We compute the
initial electric field using the infinite-lattice Green's function
of the seven-point Laplacian~\cite[Appendix~B]{liska2016}.
The magnetic field and current vanish.

\paragraph{Four-particle bunch.}
The particles move uniformly along \(+x\) before \(t=0\). Their
charges, masses, speeds and initial positions are
\[
  \begin{array}{@{}rrrrrr@{}}
    \toprule
    q & m & v_x/c & x^0/h & y^0/h & z^0/h \\
    \midrule
     0.020 & 1.00 & 0.30 & 31.25 & 6.35 & 7.15 \\
    -0.012 & 0.60 & 0.25 & 32.15 & 9.65 & 8.85 \\
     0.016 & 0.80 & 0.20 & 32.85 & 5.45 & 9.25 \\
     0.011 & 0.55 & 0.25 & 30.45 & 7.85 & 5.65 \\
    \bottomrule
  \end{array}
\]
We superpose their initial fields and memories. The net charge is
\(0.035\). The applied field enters only the particle push and is
excluded from the error norm. With \(X=x/h\), we use
\[
 B_z^{\rm ext}(x)=-\frac{8.5}{\sqrt{1-0.30^2}}
 \left[f\left(\frac{X-35.05}{1.5}\right)
      -f\left(\frac{X-40}{1.5}\right)\right],
\]
where \(f(s)=10s^3-15s^4+6s^5\) on \([0,1]\), extended by zero
to the left and unity to the right. In the reference run, the
particles pass through the magnet between steps 22 and 85.

\paragraph{Thickness study.}
A particle with \(q=0.02\) and unit mass reaches
\((5.25,6.35,7.15)h\) at \(t=0\) after uniform motion at \(0.30c\)
along \(+x\). We shift the magnet by \(-26h\) along \(x\) and
repeat each run with the magnet off.

\paragraph{Moving-charge references.}
We continue the uniform trajectories and add to their infinite-lattice
fields a correction driven by
\(\mathbf J_{\rm PIC}-\mathbf J_{\rm uniform}\) on the extended grid.
The correction starts at zero. The sum drives the next particle push.
For the uniform-motion fields we use Gauss\textendash{}Legendre
quadrature of order 128 for the bunch and 144 for the single
particle. For the layer fields and memories we use order 192,
reduced to 128 for \(L\leq8\).
We neglect the residual layer current from passage through the
upstream face before \(t=0\). In a separate test at \(0.30c\)
and \(L=6\), its first-step contribution fell to the quadrature
noise level by \(x_0=5.25h\).

\subsection{Cost measurements}
\label{app:cost-measurements}

On the \(20\times16\times16\) grid, both solvers use the same
pregenerated currents and double-precision Yee update on one core
of an Intel Core i7{-}11700F. After 12 warm-up steps, we time
12 blocks of 40 steps, alternating the solver order between blocks.
We report the median of the 480 individual field updates, excluding
compilation, initialization, particle motion and deposition.
Storage includes the six field arrays with their halo planes and
all dynamic memories. We count each Yee curl once per cell and add
the directional corrections separately at faces, edges and corners.
At \(L=12\) the matched layer and CFS-CPML use \(9.302\) and
\(7.827\)~MB and take \(2.719\) and \(1.929\)~ms per step,
respectively. Their operation count ratio is \(1.565\).

\end{appendices}

\bibliographystyle{unsrtnat}
\bibliography{references}

\end{document}